\documentclass[aps,prl,reprint,superscriptaddress,amsmath,amssymb]{revtex4-2}
\usepackage{graphicx}
\usepackage{bm}
\usepackage{flafter}
\usepackage[colorlinks=true,allcolors=blue]{hyperref}
\hypersetup{pdftitle={Quantum Antennas beyond the Chu Limit},pdfauthor={Alex Krasnok}}
\graphicspath{{./}}

\AtBeginDocument{\setcounter{topnumber}{1}\setcounter{dbltopnumber}{1}\setcounter{bottomnumber}{0}\setcounter{totalnumber}{1}}
\begin{document}
\title{Quantum Antennas beyond the Chu Limit}
\author{Alex Krasnok}
\email{akrasnok@fiu.edu}
\affiliation{Department of Electrical and Computer Engineering, Florida International University, Miami, Florida 33174, USA}
\begin{abstract}
For almost eighty years the Chu limit has told engineers how fast an antenna much smaller than the wavelength can radiate. It governs ordinary antennas, which add no power, send and receive alike, and store no energy at rest. Molecules and superconducting circuits are small antennas too, because they emit photons through an oscillating dipole. Whether they obey the limit determines how fast quantum devices can exchange photons with free space. In this Letter, we derive for the first time the condition under which a transition between two quantum states beats the limit. A constant field induces a dipole in the emitter, and this transition alone must contribute more than 3/2 times that of an ideal metal or magnetic sphere of equal size. Energy stored at rest then supplies part of the field around the emitter, so less has to leave. Of eighteen polar molecules studied here, fifteen go beyond the limit. In a direct test, a superconducting loop in free space should do so nearly tenfold, until a small change of magnetic flux brings it back. The condition tells how to choose and design small, fast emitters.
\end{abstract}
\maketitle

The mast of a naval radio station and a molecule in interstellar gas turn oscillating charge into waves far longer than themselves. A small antenna does this slowly, because the field that stays around it (the near field) holds much more energy than each cycle radiates. Wheeler and Chu turned this experience into a law~\cite{Wheeler1947,Chu1948}. The quality factor $Q$ is the stored energy divided by the energy radiated per radian, so a low $Q$ means fast emission. An antenna inside a sphere of radius $a$ that emits a dipole wave of wavelength $\lambda$ stores at least its near field outside the sphere. Its $Q$ therefore cannot lie below $Q_{\rm Chu}\approx1/x^3$, where $x=2\pi a/\lambda\ll1$. Later work made the bound rigorous~\cite{Harrington1960,Collin1964,McLean1996}, raised it for antennas made of electric currents~\cite{Thal2006}, extended it to any shape~\cite{Gustafsson2007,Yaghjian2010}, and approached it in simulated designs~\cite{Kim2010}. The limit covers ordinary antennas, which send and receive with the same pattern (reciprocal) and add no power (passive)~\cite{Gustafsson2007}. Charge oscillates in them like a mass on a spring (harmonic motion), and, unlike a magnet, they store no energy at rest (static energy). Others go beyond it with power from an amplifier or a pump~\cite{SussmanFort2009,Li2019}, or by moving magnets and electrets, their electric counterparts~\cite{Prasad2017,Bickford2019}.

\begin{figure}[t]
\includegraphics[width=\columnwidth]{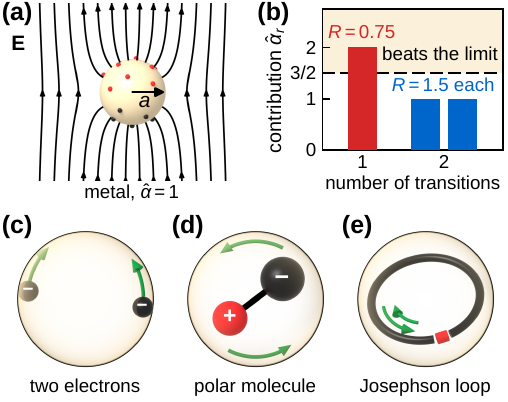}
\caption{Condition for one transition. (a) A constant field $\mathbf{E}$ induces a dipole in a conducting sphere of radius $a$ (positive charge red, negative black). The same field gives another body a dipole $\hat\alpha$ times as large (its static polarizability). (b) Contributions $\hat\alpha_r$ of single transitions in two bodies with the same total $\hat\alpha=2$. One that carries it all has the ratio $R=Q/Q_{\rm Chu}=0.75$, and two equal ones have $R=1.5$ each. A transition above the dashed line, $\hat\alpha_r=3/2$, beats the Chu limit. Such transitions occur in (c) two electrons that repel each other on a sphere and move the same way, (d) a rotating polar molecule, and (e) a superconducting loop with a thin barrier (Josephson junction, red) and current in both directions at once.}
\label{fig1}
\end{figure}

Atoms, molecules, and superconducting circuits are small antennas as well. In a transition between two quantum states, charge or current oscillates in them at the frequency of the photon, and its dipole radiates~\cite{Weisskopf1930} by the laws of antenna theory~\cite{Purcell1946,Novotny2011,Krasnok2015,Slepyan2020}. A polar molecule turns its permanent dipole, while a superconducting circuit drives charge between electrodes~\cite{Koch2007} or current around a loop~\cite{Astafiev2010}. Whether the Chu limit governs such emitters has received different answers. Atomic lifetimes were found to obey it~\cite{Latypov2026,Schantz2026}, and one study applied it to vibrating proteins~\cite{Thackston2020}. For radio emitters made of highly excited (Rydberg) atoms it was expected to fail~\cite{Latypov2024}, and laser-driven sensors made of them respond faster than it permits~\cite{Cox2018,Zhang2026}. What separates the cases is open. An ordinary antenna comes to rest once its energy has left, whereas a quantum emitter keeps fluctuating in its ground state. Can it therefore be faster? If so, size and frequency alone do not set the speed of a small quantum source or receiver.

\begin{figure}[t]
\includegraphics[width=\columnwidth]{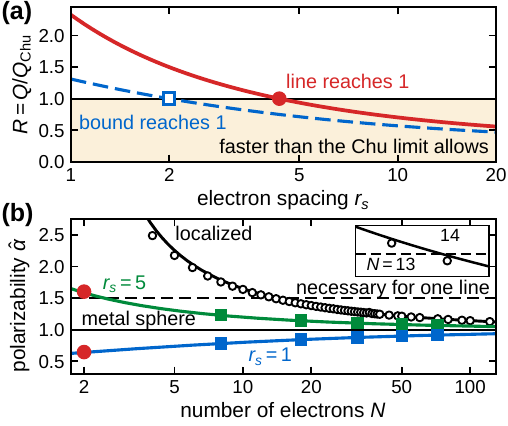}
\caption{From two electrons to many. (a) Ratio $R$ for the lowest dipole transition of two electrons on a sphere (red, exact) and its lower bound, Eq.~\eqref{eq:bound} (blue, dashed), against their spacing $r_s$ in Bohr radii. The transition, or spectral line, reaches the Chu limit (black) at $r_s=4.34$, the bound already at 2.00. (b) Static polarizability $\hat\alpha$ of $N$ electrons at $r_s=1$ (blue) and 5 (green) and for electrons localized at fixed sites (black). Lines show Eq.~\eqref{eq:law}. Red circles are exact, squares are extrapolated numerical values (coupled cluster), and open circles are classical point charges at rest. A total above the dashed line, $\hat\alpha=3/2$, is necessary but not sufficient for a line below the Chu limit. Inset, $N=13$ and 14.}
\label{fig2}
\end{figure}

In this Letter, we show what a quantum transition needs to radiate faster than the Chu limit allows, and find systems that do. What counts is the static response, the dipole that a constant field induces in the emitter. All transitions contribute to it. The radiating one alone has to supply more than 3/2 times the dipole of a conducting sphere of the same radius [Fig.~\ref{fig1}(a)]. One transition with twice the dipole of the sphere beats the limit, but two that share it equally do not [Fig.~\ref{fig1}(b)]. Two electrons that repel each other on a sphere [Fig.~\ref{fig1}(c)] cross the limit when far enough apart [Fig.~\ref{fig2}(a)]. They are the clearest example, because the model~\cite{Loos2009} itself sets the radius. Fifteen of eighteen polar molecules [Fig.~\ref{fig1}(d)] meet the condition, according to published spectroscopic data and computed radii. A superconducting loop with a Josephson junction, a thin barrier that electron pairs tunnel through [Fig.~\ref{fig1}(e)], makes the effect testable. A small change of magnetic flux should carry its transition through the limit.

\textit{What the limit bounds.}
Without loss, a source of angular frequency $\omega$ that emits at the rate $\Gamma$ into free space has the quality factor $Q=\omega/\Gamma$. This $Q$ counts only the energy that leaves as radiation, not the static energy that stays. For a harmonic source without static energy it is the usual one. A classical dipole of amplitude $p_0$ radiates the power $P=\omega^4p_0^2/12\pi\varepsilon_0c^3$. Its near field outside the sphere holds the energy $W_{\rm ext}=p_0^2/12\pi\varepsilon_0a^3$ at the peak. If all of it has to leave with the wave, then $Q\ge\omega W_{\rm ext}/P=1/x^3$, the Chu limit. A quantum emitter that decays from an excited state to its ground state gives up $\hbar\omega$. With $\Gamma=\omega^3d^2/3\pi\varepsilon_0\hbar c^3$~\cite{Weisskopf1930}, where the transition dipole $d$ is the matrix element of the dipole between the two states, it radiates as much as a classical dipole of amplitude $p_0=2d$. To leading order in $x$, the ratio $R$ to the Chu limit is
\begin{equation}
R\equiv\frac{Q}{Q_{\rm Chu}}=\frac{\hbar\omega}{W_{\rm ext}},\qquad W_{\rm ext}=\frac{d^2}{3\pi\varepsilon_0a^3}.
\label{eq:ratio}
\end{equation}
For a magnetic dipole $m$, $\mu_0m^2$ replaces $d^2/\varepsilon_0$. Below the limit, $R<1$, the photon carries less energy than the near field of a classical antenna of equal power.

The balance of energy shows why ordinary antennas have $R\ge1$. In a reciprocal body with harmonic motion, kinetic and potential energy are separate, and the dipole of each mode is proportional to its amplitude. One quantum then raises the energy of the outer dipole field by $W_{\rm ext}/2$ and the total potential energy by $\hbar\omega/2$. Together they give (Sec.~S1 of the Supplemental Material~\cite{SM})
\begin{equation}
R=1+\frac{2\Delta U_{\rm in}}{W_{\rm ext}},
\label{eq:linear}
\end{equation}
where $\Delta U_{\rm in}$ is the change of all other potential energy. For a harmonic mode, classical or quantum, the Chu limit thus stands if $\Delta U_{\rm in}\ge0$. For any other source, even one that responds linearly to a weak probe, $R$ is a comparison with ordinary antennas. Two features lead below the limit, even in classical sources. The oscillation may release static energy, which falls as the charges swing out, like the counterweight of an elevator, and supplies part of the near field ($\Delta U_{\rm in}<0$). Examples are an electret on a soft spring~\cite{Bickford2019} and a Josephson junction biased at the maximum of its energy~\cite{Yi2026}. The near field may also persist. A rotating molecule, like a spinning magnet~\cite{Prasad2017}, has a dipole of constant length, so its near field exists before the emission and remains after it. The photon carries away only the rotational energy.

\begin{figure}[t]
\includegraphics[width=\columnwidth]{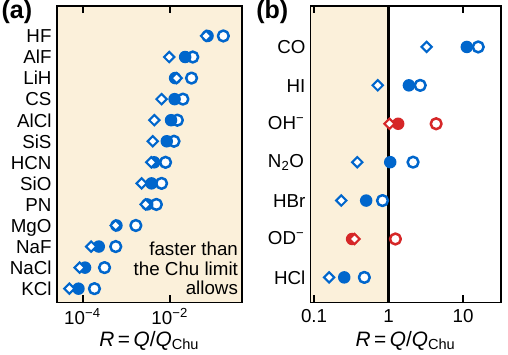}
\caption{Ratio $R$ for the first rotational line of (a) molecules far below the Chu limit and (b) molecules and ions close to it. Symbols show spheres that leave 1\% (filled circles) or 0.1\% (open circles) of the transition dipole outside and spheres with 99.9\% of the electrons (diamonds). Lifetimes of the ions (red) are 193~s, measured for OH$^-$, and 810~s, predicted for OD$^-$.}
\label{fig3}
\end{figure}

\textit{Condition for one transition.}
The static polarizability $\hat\alpha$ measures the static response. A constant field $E$ induces the dipole $4\pi\varepsilon_0a^3\hat\alpha E$, so that $\hat\alpha=1$ for a conducting sphere of radius $a$. For a magnetic dipole the reference is an ideal magnetic sphere (infinite permeability). In the ground state $\hat\alpha$ is a sum over transitions, because the field mixes in excited states. The one that radiates contributes $\hat\alpha_r=d^2/2\pi\varepsilon_0a^3\hbar\omega$, and Eq.~\eqref{eq:ratio} becomes
\begin{equation}
R=\frac{3}{2\hat\alpha_r}.
\label{eq:line}
\end{equation}
A transition to the ground state is faster than the Chu limit allows if and only if it alone contributes $\hat\alpha_r>3/2$. At $\hat\alpha_r=1$ it has $R=3/2$, the known limit of electric dipole antennas made of currents alone~\cite{Thal2006}.

The total $\hat\alpha$ says less. A body in its ground state cannot respond before a wave arrives (causality) and can only take energy from a weak one (passivity). These two properties bound every transition of a reciprocal body [Fig.~\ref{fig2}(a), Sec.~S2],
\begin{equation}
R\ge\frac3F,\qquad F=1+2\hat\alpha.
\label{eq:bound}
\end{equation}
This follows from sum rules, known for antennas and scatterers~\cite{Gustafsson2007,Sohl2007,Bernland2011}, that tie all frequencies to the static response. The number $F$ is the flux of the dipole part of the static field through one hemisphere, relative to empty space. A transition below the limit therefore exists only in a body that gathers more flux than a conductor, $F>3$, which linear matter without static charges or moments never does~\cite{Sjoberg2009}. An electric transition even needs $\hat\alpha>3/2$, because every term in $\hat\alpha$ is positive. Neither condition is sufficient, as the two equal transitions in Fig.~\ref{fig1}(b) show.

\textit{Two electrons.}
One parameter describes the two electrons on a sphere, their spacing in units of the Bohr radius $a_{\rm B}$, $r_s=2a/(a_{\rm B}\sqrt N)$ with $N=2$. Far apart they are known to be easier to polarize than a conductor~\cite{Shytov2006}. We solve the Schr\"odinger equation, numerically exactly, for the transition that radiates, in which both electrons shift to the same side (Sec.~S3). At $r_s=5$, or $a=0.187$~nm, the photon energy of 3.73~eV and the dipole $d=0.623\,ea$, with the electron charge $e$, give $R=0.937$. The transition supplies 99.99\% of the total $\hat\alpha=1.601$.

The body gathers more flux than a conductor from $r_s=2.00$ on, yet the transition crosses the Chu limit only at $r_s=4.34$, where its contribution $\hat\alpha_r$ reaches 3/2 [Fig.~\ref{fig2}(a)]. At $r_s=5$ the excitation adds $0.448\,W_{\rm ext}$ to the outer dipole field, 0.224 to the dipole field inside the sphere, and 0.681 to the kinetic energy. The higher multipoles, the quadrupole and finer parts of the field, lose 0.416, and the sum is $R$. In the ground state the electrons stay on opposite sides, which stores static energy in these multipoles, and moving both to one side releases part of it.

\begin{figure*}[t]
\includegraphics[width=\textwidth]{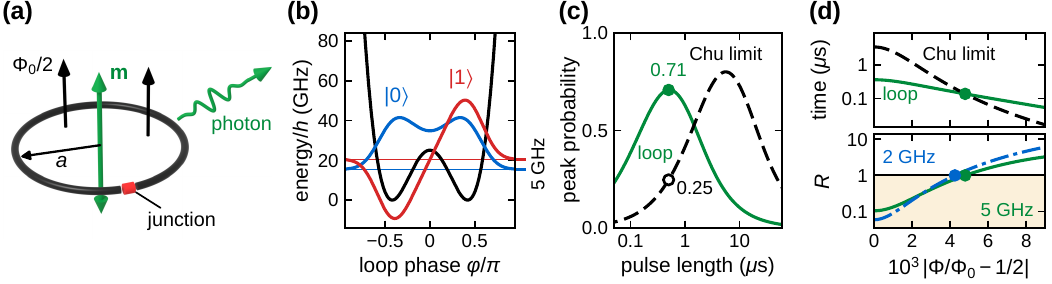}
\caption{Superconducting antenna, calculated in vacuum. (a) Loop of radius $a$ with one Josephson junction (red), threaded by half a flux quantum $\Phi_0/2$, and its transition dipole $\mathbf{m}$. (b) Potential energy (black) and the two lowest states of the 5~GHz loop, offset by their energies (thin lines), against the phase $\varphi$, the flux of the loop current in units of $\Phi_0/2\pi$. (c) Peak probability that a photon in a converging Gaussian dipole pulse excites this loop, loss included (green), or a lossless classical antenna at the Chu limit (dashed), against the pulse length at half maximum. (d) Radiative lifetime of the loop (green) and the Chu limit (dashed) against the flux offset. Below, $R$ for this loop (green) and one of 0.5~mm and 2~GHz (blue). Circles mark 0.5~$\mu$s in (c) and $R=1$ in (d).}
\label{fig4}
\end{figure*}

\textit{Many electrons.}
The response of many electrons approaches that of a conductor. If their density changes little over their spacing $r_sa_{\rm B}$ (Sec.~S3),
\begin{equation}
\frac{1}{\hat\alpha}=1-\frac{g(r_s)}{\sqrt N}.
\label{eq:law}
\end{equation}
The function $g$ contains the kinetic energy of a uniform electron gas and its exchange and correlation energies~\cite{Attaccalite2002}, which the electrons gain by avoiding one another. Their effect fades as $1/\sqrt N$, like the ratio of electron spacing to radius. In a dilute gas the gain wins, so $g>0$ and $\hat\alpha>1$. For 8 to 72 electrons in filled shells, the coupled-cluster method for interacting electrons~\cite{Raghavachari1989,Sun2020} agrees with Eq.~\eqref{eq:law} within about 0.4\% for $0.7\le r_s\le7$ [Fig.~\ref{fig2}(b)].

This law leaves out rotation of all electrons together. Within it, an electric transition below the Chu limit requires $g>\sqrt N/3$, whereas $g$ stays below 1.244, its value for localized electrons. No single transition can therefore cross the limit for $N\ge14$ (Sec.~S3), although the margin at $N=14$ is narrow ($\sqrt{14}/3=1.247$).

\textit{Molecules and atoms.}
A rotating molecule keeps its near field. Its first rotational line, the transition between the two lowest rotational states, lies below the Chu limit if the molecule is smaller than the critical radius $a_c=(\Gamma c^3/\omega^4)^{1/3}$. This radius contains only spectroscopic data. We take $\omega$ from databases~\cite{Schoier2005,Pickett1998,Endres2016} and $\Gamma$ from the permanent dipole $\mu$, measured by the shift of lines in an electric field (Stark effect), with $d=\mu/\sqrt3$ (Sec.~S4). A molecule has no sharp edge, so we compare $a_c$ with three spheres around the center of mass, from computed electron densities. The first leaves 1\% of the transition dipole outside, the second 0.1\%, and the third encloses 99.9\% of the electrons.

We choose eighteen linear molecules with paired electrons that span permanent dipoles from 0.11 to 10.3~debye (1~debye is $0.21\,e$\,\AA). The fifteen with more than 0.8~debye lie below the limit for all three radii (Fig.~\ref{fig3}). At the 1\% radius the line of KCl is 13\,000 times faster than the limit allows [Fig.~\ref{fig3}(a)]. HBr comes closest, with a factor of 2 at this radius and $R=0.83$ at the 0.1\% radius [Fig.~\ref{fig3}(b)]. N$_2$O sits at the limit and HI a factor of 2 above it, but both change sides with the radius. CO stays above, by a factor of 11.

Molecular ions circle in storage rings until they radiate, which gives the lifetime itself. The two values for the hydroxide ion (OH$^-$), 193(7)~s~\cite{Meyer2017} and 183(35)~s~\cite{Schmidt2017,Eklund2018}, put $R$ near 1.3. From the first we predict 810(25)~s for OD$^-$, in which deuterium replaces hydrogen (Sec.~S4). Its $R$ is about 0.3 at the 1\% radius and 1.2 at the 0.1\% radius.

The strongest lines of H, Na, Rb, and Cs lie above the limit by factors of 13 to 230 (Sec.~S5). The jump to a higher orbital makes $\hbar\omega$ large. Between highly excited circular orbits of hydrogen $\hbar\omega$ is small, and $R<1$ from about the tenth orbit on. Whether the limit holds for an atom thus depends on the transition. Both the finding that atoms obey it~\cite{Latypov2026,Schantz2026} and the expectation that highly excited ones beat it~\cite{Latypov2024} can be right.

\textit{A superconducting antenna.}
Equation~\eqref{eq:ratio} asks for a large dipole and a small photon energy. A superconducting loop with a Josephson junction (flux qubit) combines the two [Fig.~\ref{fig4}(a)]. A transmon, a junction shunted by a large capacitor, stays above the limit, because its almost harmonic charge oscillation~\cite{Koch2007} releases no static energy. At an applied flux of half a flux quantum, $\Phi_0/2=h/4e$, two opposite lossless currents have the same energy if tunneling through the energy barrier between them is neglected~\cite{Friedman2000,Mooij1999,vanderWal2000}. Tunneling mixes them into two states, whose small energy difference is the photon energy [Fig.~\ref{fig4}(b)], while the currents form a large magnetic dipole.

We design a niobium loop of radius 0.2~mm and wire radius 4~$\mu$m. Its total capacitance is 10~fF, and its junction carries up to 0.447~$\mu$A without a voltage (the critical current). The Schr\"odinger equation of the circuit (Sec.~S6) gives a line at 5~GHz with $\hat\alpha_r=14.3$ and $R=0.105$. In free space the loop emits its photon in 0.36~$\mu$s. The Chu limit requires at least 3.5~$\mu$s. On silicon, with the junction retuned to 5~GHz, the added capacitance raises $R$ to 0.17--0.39. The near field of the loop persists, because both states carry currents of similar size. Exciting the loop adds only 0.11~$W_{\rm ext}$ to the outer field, against 0.5 for a harmonic mode. The junction also releases static energy, 90\% of what the other energies gain. At 2~GHz, a loop of radius 0.5~mm beats the limit 17-fold.

A ratio below one does not by itself prove quantum motion. With a smaller critical current the potential energy has one well, and the junction, biased at the maximum of its energy, releases static energy without tunneling. Treated classically, such a circuit of the same size, capacitance, and frequency would reach $R=0.075$, less than the quantum loop. Counterintuitively, the zero-point motion of its ground state spoils this gain. It moves the line to 20~GHz, where $R=1.2$ (Sec.~S6). In our two designs tunneling is essential, since a classical loop would settle in one of the two currents, where $\hat\alpha\le0.10$.

The 5~GHz loop is also a fast receiver. A photon that converges on it as a dipole wave~\cite{Stobinska2009} in a Gaussian pulse of 0.5~$\mu$s excites it with a probability that peaks at 0.71, loss included. A lossless classical antenna at the Chu limit reaches 0.25 [Fig.~\ref{fig4}(c), Sec.~S6]. Smaller loops go further, until noise of the magnetic flux~\cite{Yan2016} outweighs their radiation (Secs.~S6 and S7).

\textit{What a measurement would show.}
The magnetic flux provides a direct test [Fig.~\ref{fig4}(d)]. An offset from half a flux quantum favors one current direction in the 5~GHz loop and raises the frequency. At 11.2~GHz the radiative lifetime has shortened from 0.36 to 0.14~$\mu$s. The time at the Chu limit, $\tau_{\rm Chu}=Q_{\rm Chu}/\omega$, falls even faster, from 3.46 to 0.14~$\mu$s, so $R$ reaches one at an offset of $4.8\times10^{-3}\,\Phi_0$.

A short lifetime alone does not exclude loss as its cause. If the loop relaxes in the time $T_1$, a fraction $\eta_{\rm r}$ of the decays emits a photon, and the surroundings speed up this emission $G$ times, then $R=GT_1/\eta_{\rm r}\tau_{\rm Chu}$. With the flux noise of smaller flux qubits and weak loss in the insulators we expect $T_1=0.32$~$\mu$s and $\eta_{\rm r}=0.88$. At this $T_1$ and $G=1$ a radiated fraction above 0.093 already means $R<1$. An uncertainty interval of $R$ entirely below one at half a flux quantum would show that the loop beats the limit. An interval above one would refute this, and an interval containing one would decide nothing. The crossing also tests the model, whose parameters the spectrum determines before the radiated fraction is measured.

\textit{Conclusion.}
A quantum emitter can radiate faster than the Chu limit allows an antenna of its size and frequency. It does so when one transition to the ground state, taken alone, makes it more than 3/2 times as polarizable as an ideal metal or magnetic sphere of that size. The limit itself stands for passive, reciprocal antennas with harmonic motion and no static energy. They supply the whole near field anew for every photon. An emitter can instead keep a near field in its ground state or draw on static energy, as a biased classical circuit can too. The condition needs only three numbers, the radius, the transition dipole, and the frequency. It can therefore select fast emitters and receivers for small quantum devices. In a superconducting loop the magnetic flux moves such a transition through the limit, so one device can show both sides.

\begin{acknowledgments}
The author thanks Florida International University for the high-performance computing resources of the Roary cluster. This work received no external funding.
\end{acknowledgments}

\section*{Data availability}
The spectroscopic data that support the findings of this article are publicly available in the databases~\cite{Schoier2005,Pickett1998,Endres2016} and papers cited in the text. The computed data, among them unrounded line data and radii, coupled-cluster values before extrapolation, and flux grids, are not publicly available. They are available from the author upon reasonable request.

\section*{Competing interests}
The author declares no competing interests.

\section*{AI Use Disclosure}
The author used a large language model (LLM) to edit the final version of the manuscript and to write the Python code and scripts for the calculations. The author checked this work.

\ifdefined\bibsep\setlength{\bibsep}{0pt plus 0.5pt}\fi

\end{document}